\documentclass[pdflatex, sn-mathphys-num]{sn-jnl}

\usepackage{xr}
\usepackage{soul}
\usepackage{float}
\usepackage{amsthm}
\usepackage{lipsum}
\usepackage{lineno}
\usepackage{amsmath}
\usepackage{amssymb}
\usepackage{xstring}
\usepackage{commath}
\usepackage{comment}
\usepackage{amsfonts}
\usepackage{booktabs}
\usepackage{enumitem}
\usepackage{graphicx}
\usepackage{listings}
\usepackage{manyfoot}
\usepackage{mathrsfs}
\usepackage{multirow}
\usepackage{placeins}
\usepackage{textcomp}
\usepackage{mathtools}
\usepackage{todonotes}
\usepackage{pdfcomment}
\usepackage{chemformula}
\usepackage[table]{xcolor}
\usepackage[title]{appendix}

\newif\ifisdraftmode
\isdraftmodefalse
\usepackage[%
    \ifisdraftmode draft \else final \fi,
    commentmarkup=footnote,
    commandnameprefix=always,
    ulem={normalem}%
]{changes}

\theoremstyle{thmstyleone}

\theoremstyle{thmstyletwo}

\theoremstyle{thmstylethree}

\excludecomment{tutorial}
\newcommand{\micron}[1]{#1~{\textmu}m}

\newcommand{\degs}[1]{#1$^\circ$}

\sethighlightmarkup{\colorbox{authorcolor}{#1}}
\setdeletedmarkup{\color{red}\sout{#1}}
\definecolor{DS}{HTML}{4466ff}
\definecolor{DM}{HTML}{bb3344}
\definecolor{MN}{HTML}{999933}
\definecolor{JS}{HTML}{44aa99}
\definecolor{AI}{HTML}{cc6633}
\definecolor{AA}{HTML}{8a44aa}
\definechangesauthor[name=David Serban, color=DS]{DS}
\definechangesauthor[name=Dennis Meier, color=DM]{DM}
\definechangesauthor[name=Marcus Newton, color=MN]{MN}
\definechangesauthor[name=Jan Schultheiss, color=JS]{JS}
\definechangesauthor[name=Autorus Inorganicus, color=AI]{AI}
\definechangesauthor[name=Aly Abdeldaim]{AA}
\sethighlightmarkup{\begingroup
    \sethlcolor{authorcolor!30}
    \hl{#1}\endgroup
}

\newcommand{\currentversion}{v0.4}

\NewDocumentCommand{\vadded}{m O{} m}{\IfStrEq{#1}{\currentversion}{\chadded[#2]{#3}}{#3}}
\NewDocumentCommand{\vdeleted}{m O{} m}{\IfStrEq{#1}{\currentversion}{\chdeleted[#2]{#3}}{}}
\NewDocumentCommand{\vreplaced}{m O{} m m}{\IfStrEq{#1}{\currentversion}{\chreplaced[#2]{#3}{#4}}{#3}}
\NewDocumentCommand{\vcomment}{m O{} m}{\IfStrEq{#1}{\currentversion}{\chcomment[#2]{#3}}{}}
\NewDocumentCommand{\vhighlight}{m O{} m}{\IfStrEq{#1}{\currentversion}{\chhighlight[#2]{#3}}{}}
\NewDocumentCommand{\vtodo}{m O{} m}{\ifisdraftmode\IfStrEq{#1}{\currentversion}{\IfSubStr{#2}{id=}{\StrBetween[1,1]{#2,id=}{id=}{,}[\extractedid]\todo[line,
            prepend,
            color=\extractedid!20,
            bordercolor=\extractedid,
            size=\tiny]{\textbf{\extractedid:} #3}}{\todo[line,
            color=yellow!20,
            bordercolor=orange,
            size=\tiny]{#3}}}{}\fi}
\NewDocumentCommand{\vbubble}{m O{} m}{\ifisdraftmode\IfStrEq{#1}{\currentversion}{\IfSubStr{#2}{id=}{\StrBetween[1,1]{#2,id=}{id=}{,}[\extractedid]\pdfcomment[icon=Comment, color=\extractedid, opacity=.3]{\extractedid: #3}
        }{}}{}\fi}

\newcommand{\BeamlineID}{Beamline I16~}
\newcommand{\BeamtimeID}{MM38039-1~}

\begin{document}
    
    \title{%
        Three-Dimensional Imaging Reveals Heterogeneous Topological String Networks in Dysprosium Indate}
    
    \author*[1]{\fnm{David}\sur{Serban}}
    \email{d-a.serban@soton.ac.uk}
    \author[1]{\fnm{Mansoor}\sur{Nellikkal}}
    \author[2]{\fnm{Katharina}
        \sur{Wolk}}
    \author[2,3]{\fnm{Jan}\sur{Schultheiß}}
    \author[2,4,5]{\fnm{Dennis}\sur{Meier}}
    \author[6]{\fnm{Aly}\sur{Abdeldaim}}
    \author[6]{\fnm{Alessandro}\sur{Bombardi}}
    \author*[1]{\fnm{Marcus C.}\sur{Newton}}
    \email{m.c.newton@soton.ac.uk}

    \affil[1]{%
        \orgdiv{Department of Physics \& Astronomy},
        \orgname{University of Southampton},
        \city{Southampton},
        \country{UK}}
    \affil[2]{\orgdiv{Department of Materials Science and Engineering},
        \orgname{Norwegian University of Science and Technology (NTNU)},
        \postcode{7491},
        \city{Trondheim},
        \country{Norway}}
    \affil[3]{Centre for Materials Science and Nanotechnology (SMN), University of Oslo, 0371, Oslo, Norway}
    \affil[4]{\orgdiv{Faculty of Physics and Center for Nanointegration Duisburg-Essen (CENIDE)},
        \orgname{University of Duisburg-Essen},
        \city{Duisburg},
        \country{Germany}}
    \affil[5]{\orgname{Research Center Future Energy Materials and Systems},
        \orgaddress{\street{Research Alliance Ruhr},
            \postcode{44780}},
        \state{Bochum},
        \country{Germany}}
    \affil[6]{\orgname{Diamond Light Source},
        \orgaddress{\street{Harwell Oxford Campus}},
        \city{Didcot},
        \state{Oxfordshire},
        \country{UK}}

    \listofchanges

    \abstract{%
        Topological defects, such as vortices and strings, play a critical role in determining the functional properties of ferroic and quantum materials.
        However, the three-dimensional spatial trajectory and internal connectivity of these defects remain experimentally elusive, limiting our understanding of their spatial organisation and interactions with crystal boundaries.
        In this work we demonstrate the utility of Bragg Coherent Diffractive Imaging (BCDI) to reconstruct the three-dimensional internal phase distribution of \ch{DyInO3} microparticles, providing a direct volumetric visualisation of one-dimensional topologically protected strings.
        By analysing serial cross-sections, the spatial trajectories of multiple defect cores are traceable, thus allowing the mapping of topological strings.
        Our results reveal the winding direction of isolated and looped strings that reconnect within the volumes of four crystals.
        Quantitative analysis using path distribution functions and alignity metrics reveals an intricate distribution of networks of topological strings, primarily found in the shells of each of the crystals.
        The observed volumetric string densities can vary between the reconstructed crystals even by an order of magnitude (between 22.6 and 305.8~strings/\textmu m$^3$).
        These findings offer new insights into the feasibility of imaging \ch{DyInO3} microparticles and the stabilisation and control of topological states within.}
    
    
    \maketitle
    
\section{Introduction}\label{sec:Introduction}
    The search for novel quantum materials capable of hosting emergent phenomena is a central theme in modern condensed matter physics~\cite{%
        Keimer_Moore_2017,
        Tokura_et_al_2017}.
    Within this landscape, the hexagonal indates (h--\textit{R}\ch{InO3}, where \textit{R} = Y, Eu-Ho~\cite{%
        Pistorius_Kruger_1976,
        Shukla_et_al_2018}%
    ) have emerged as a compelling material class, combining unconventional magnetic behaviour with improper ferroelectricity~\cite{%
        clark2019two,
        Nordlander_et_al_2022,
        nordlander2025signatures}.
    For example, dysprosium indium oxide (\ch{DyInO3}) exhibits geometrically frustrated magnetic interactions~\cite{%
        Xu_et_al_2023,
        Gordon_et_al_2018}
    and has been suggested as a potential quantum spin-liquid candidate~\cite{%
        Xu_et_al_2023}.
    Materials such as \ch{DyInO3} are improper ferroelectrics, where polarity arises not from conventional polar instability but from a collective, geometric buckling of \ch{InO5} polyhedra that breaks inversion symmetry.
    This mechanism is analogous to that observed in the isostructural hexagonal manganites (h--\textit{R}\ch{MnO3})~\cite{%
        VanAken_et_al_2004}%
    , giving rise to a network of topologically protected domain structures and providing a promising platform for domain-wall nanoelectronics~\cite{%
        Catalan_et_al_2012,
        Meier_Selbach_2022}
    or applications as capacitors~\cite{%
        Ruff_et_al_2017}.

    While the synthesis of \ch{DyInO3} was reported as early as 1961~\cite{%
        Schneider_1961}
    and further detailed in 1976~\cite{%
        Pistorius_Kruger_1976}%
    , its ferroelectric phase transition~\cite{%
        Tohei_et_al_2009}
    and the resulting topological domain structure~\cite{%
        Xu_et_al_2023}
    remain comparatively unexplored experimentally.
    Established imaging techniques, including Piezoresponse Force Microscopy (PFM)~\cite{%
        kalinin2007nanoscale,
        Soergel_2011, gruverman2019piezoresponse}%
    , Scanning Electron Microscopy (SEM)~\cite{%
        le1989study,
        potnis2011review,
        Hunnestad_et_al_2020}%
    , and Transmission Electron Microscopy (TEM)~\cite{%
        wu2015recent,
        li2019real,
        moore2021aberration}%
    , have provided extensive insight into ferroelectric domain structures in intricate oxides~\cite{%
        jungk2010electrostatic,
        choi2010insulating,
        holtz2017topological,
        roede2021contact}.
    However, PFM and SEM predominantly probe surfaces, while TEM relies on thin specimens, limiting direct access to three-dimensional (3D) bulk domain structures.
    Resolving this 3D structure is particularly important for topological domain networks, where domain-wall connectivity, geometry, and curvature are intrinsically 3D and can directly influence the spatial distribution of bound charges and local carrier densities~\cite{%
        eliseev2011static,
        roede2022third}.

    Bragg Coherent Diffractive Imaging (BCDI) is a lensless X-ray microscopy technique that enables 3D imaging of crystalline materials with Ångström sensitivity to lattice displacements~\cite{%
        Robinson_Harder_2009}.
    By combining coherent X-ray diffraction with iterative phase retrieval~\cite{%
        Gerchberg_Saxton_1972,
        Fienup_1978,
        Miao_et_al_2000}%
    , BCDI reconstructs the complex-valued 3D electron density of a crystal, providing access to both its morphology and internal displacement field, $\mathbf{u}(\mathbf{r})$~\cite{%
        Robinson_Vartanyants_2001,
        Newton_et_al_2010}.
    The reconstructed phase, $\phi$, is the projection of the atomic displacement along the scattering vector ($\phi$=\textbf{Q}$\cdot$\textbf{u}), from which detailed 3D displacement fields are derived~\cite{%
        Newton_et_al_2010,
        Robinson_Vartanyants_2001,
        Robinson_Harder_2009}.
    BCDI has been successfully applied to quantify strain fields and domain structures in a wide range of functional oxides~\cite{%
        Newton_et_al_2010,
        Ulvestad_et_al_2014,
        Serban_et_al_2024}%
    , including hexagonal manganites~\cite{%
        Mokhtar_et_al_2024,
        Najeeb_et_al_2024,
        Najeeb_et_al_2025}%
    , providing a compelling basis for extending this approach to the h--\textit{R}\ch{InO3} family.
    Here, we apply BCDI to \ch{DyInO3} to resolve its 3D domain structure and associated lattice distortions, providing direct insight into the bulk topology and morphology of its ferroelectric domain network.
    
    We have observed vortices in \ch{DyInO3} with properties consistent with continuous, one-dimensional topologically protected strings that propagate through the crystal volume rather than being confined to the surface.
    By utilising BCDI, we achieve the high-resolution 3D imaging necessary to resolve the internal lattice displacement fields associated with these defects.
    This approach allows us to move beyond standard two-dimensional surface probes and explicitly plot the volumetric trajectories of the strings throughout the crystal.
    This 3D mapping provides a unique framework to investigate the connectivity and spatial distribution of the topological network, revealing how these strings navigate geometric constraints~-- specifically focusing on the variations in string density and interior migration that distinguish this system from previously studied oxides.
    
\section{Results}\label{sec:Results}
\begin{figure*}[!h]
        \centering
        \includegraphics[%
            width=\textwidth]{%
            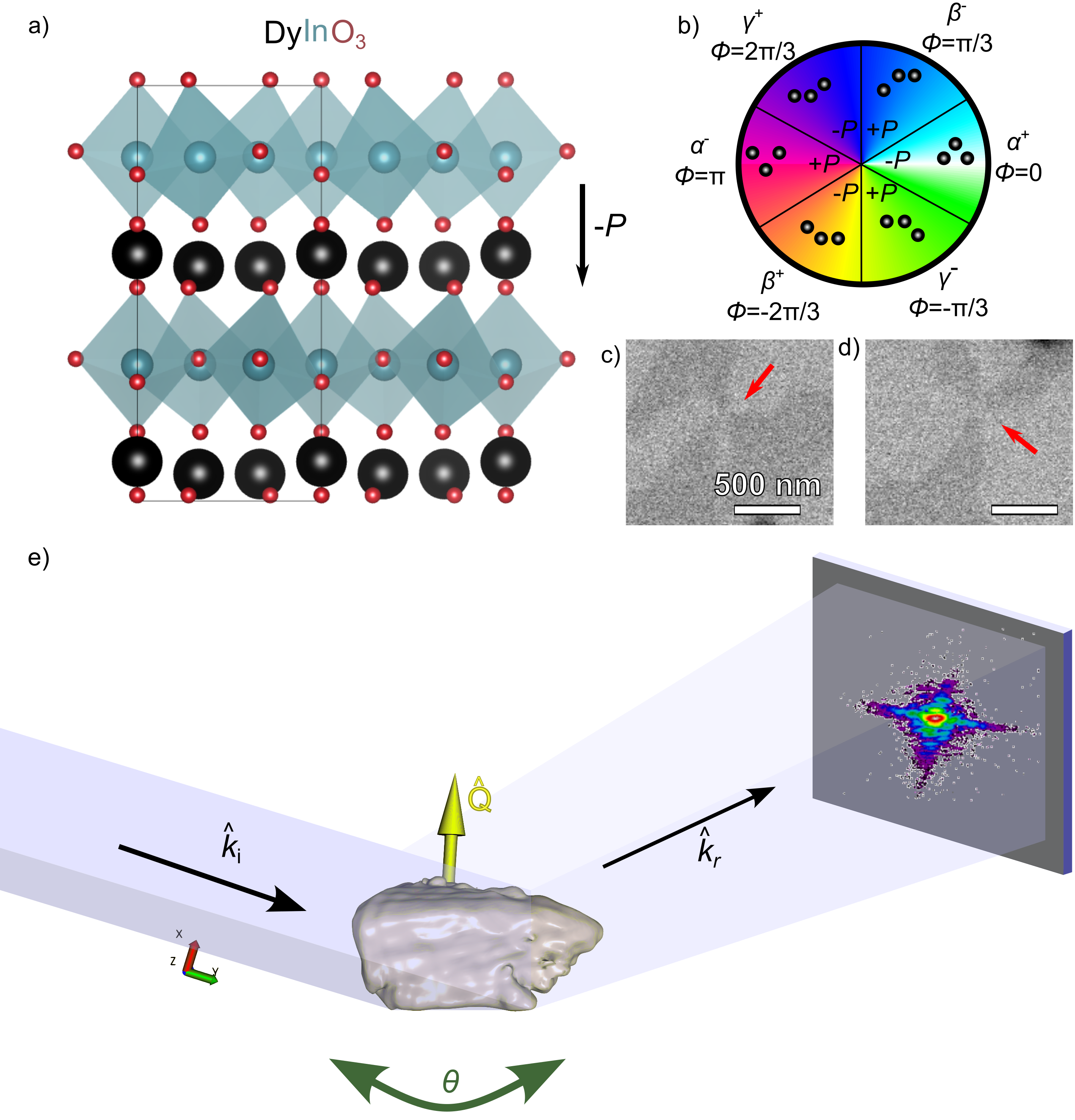}
        \caption[%
            Crystal and ferroelectric domain structure of \ch{DyInO3} and BCDI experimental geometry%
        ]{%
            \textbf{%
                Crystal and ferroelectric domain structure of \ch{DyInO3} and BCDI experimental geometry.}
            \textbf{a)}
            Atomic structure of ferroelectric \ch{DyInO3}, illustrating the structural distortion associated with the spontaneous polarisation along the crystallographic $c$-axis.
            Dy, In, and O atoms are shown in black, teal, and red, respectively; the shaded teal polyhedra represent the \ch{InO5} trigonal bipyramids.
            The black frame outlines one crystallographic unit cell.
            Crystallographic data were obtained from Ref.~\cite{%
                Xu_et_al_2023}.
            \textbf{b)}
            Six structural domain variants represented by the phase $\phi$ of the trimerisation order parameter and their associated $+P$ and $-P$ polarisation states.
            The six variants meet at characteristic vortex and antivortex cores.
            The dots illustrate the corresponding Dy displacement configurations.
            Adapted from Ref.~\cite{%
                holtz2017topological}.
            \textbf{c,d)}
            SEM images of a polished \ch{DyInO3} polycrystal showing characteristic domain contrast at the meeting points of topological strings vortex lines with the surface, indicated by red arrows.
            \textbf{e)}
            Schematic of the BCDI experimental geometry used to access the 3D domain structure of individual \ch{DyInO3} particles.
            Coherent X-ray diffraction around a selected Bragg reflection was recorded while rocking the particle through the Bragg condition.}
        \label{fig:ExpSetup}
    \end{figure*}

    We begin our analysis by considering the structural origin of the ferroelectric domain structure in hexagonal \ch{DyInO3}.
    The improper ferroelectric phase transition is driven by a structural trimerisation ($P6_3/mmc \rightarrow P6_3cm$ upon cooling)~\cite{%
            Tohei_et_al_2009}%
    , dominated by the tilting of the \ch{InO5} trigonal bipyramids (\textbf{Figure~\ref{fig:ExpSetup}a}).
    The trimerisation produces three structural antiphase variants, $\alpha$, $\beta$, and $\gamma$, each coupled to one of two polarisation states along the crystallographic $c$-axis.
    This results in six coupled structural and ferroelectric domain states, conventionally denoted $\alpha^{+}$, $\beta^{-}$, $\gamma^{+}$, $\alpha^{-}$, $\beta^{+}$, and $\gamma^{-}$, corresponding to six discrete values of the structural phase $\phi$ separated by $\pi/3$ (Figure~\ref{fig:ExpSetup}b)~\cite{%
        VanAken_et_al_2004,
        holtz2017topological}.
    Around a vortex or antivortex, the six domain states occur sequentially, with the polarisation alternating between $+P$ and $-P$.
    Their meeting points form topologically protected vortex and antivortex defects, whose non-zero winding prevents their removal by continuous local rearrangements of the domain structure,
    which extend as lines through the 3D crystal.
    The resulting topological constraint stabilises the domain network against local perturbations, making these defects robust structural features of the material.
    SEM of polished \ch{DyInO3} polycrystals reveals the corresponding surface domain structure, with the red arrows in Figure~\ref{fig:ExpSetup}c,d marking the meeting points of the topological strings with the surface (Figure~\ref{fig:ExpSetup}c and d; processing and imaging details are provided in the Methods).

    To next probe this 3D structure, individual \ch{DyInO3} crystals were investigated by BCDI using the experimental geometry illustrated in Figure~\ref{fig:ExpSetup}e.
    Measurements were performed at the I16 beamline of Diamond Light Source using 9~keV X-rays.
    Coherent X-ray diffraction around a selected Bragg reflection provides access to the crystal morphology and internal lattice displacement field, enabling the trajectories of the topological strings to be resolved throughout the crystal volume.
    All crystals were reconstructed using the same phase-retrieval procedure to ensure consistent comparison between datasets, with further details provided in the Methods section~\cite{%
        Newton_et_al_2012}.
    
\begin{figure}[!h]
    \includegraphics[%
        width=\textwidth]{%
        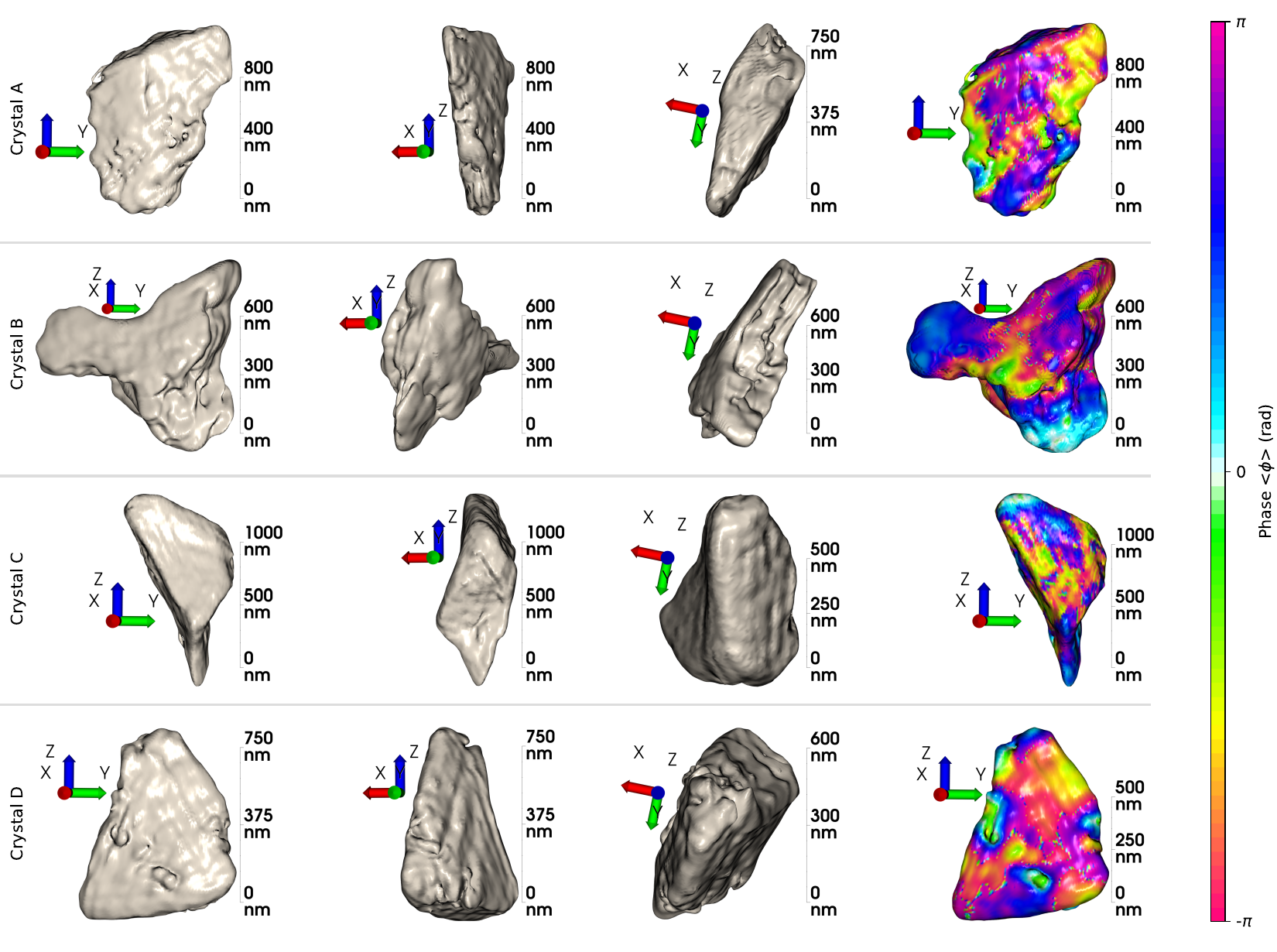}
    \caption[%
    Final morphologies of the four reconstructed microparticles.%
    ]{%
        \textbf{%
            Final morphologies of the four reconstructed microparticles.}
        Each crystal is rendered to contain the density as determined from 90\% of the total experimental data.
        Each row is dedicated to individual particles labelled accordingly to the side, Crystal~A being the only particle subjected to heat treatment.
        Each subfigure contains a coordinate system on the bottom left corner to assist with the orientation of the visualised microparticles.
        These axes show the direction of the incoming X-ray beam (y), the direction around which the crystal is rocked (z), and the vector pointing towards the ceiling of the laboratory (x), as drawn in Figure~\ref{fig:ExpSetup}e.
        The general shape of the reconstructed crystals is lamellar, most being elongated in two directions, but thin in the third.
        The dimensions of the reconstructions are $\approx$400$\times$950$\times$1350~nm$^3$ for crystal A, and $\approx$400$\times$1150$\times$1050~nm$^3$, $\approx$500$\times$1350$\times$1550~nm$^3$, and $\approx$350$\times$800$\times$900~nm$^3$ for crystals B, C, and D, respectively.
        Each individual subfigure contains its respective object as tightly as possible, to maximise the amount of displayed detail.
        Thus, each scale bar is unique to its respective subfigure (this is also valid throughout the rest of the manuscript).
        The right-most column displays the respective crystals with a mapped surface phase.}
    \label{fig:Reconstructions}
    \end{figure}

    The 3D morphologies of the reconstructed microparticles are illustrated in \textbf{Figure~\ref{fig:Reconstructions}}.
    Each row represents a specific crystal viewed along its primary Cartesian axes rendered as an isosurface at 10\% of the maximum reconstructed amplitude.
    Overall, we have successfully reconstructed the morphologies of four crystals labelled from A to~D, of which only crystal~A belongs to the heat-treated substrate (see Section~\ref{sec:Methods}).
    In the right column of Figure~\ref{fig:Reconstructions}, the same crystals also have their surface phase distribution mapped.
    Note that the thin isophase lines covering the surfaces are recurrent throughout all the figures displaying the phase and they are artifacts generated by the visualisation software (see Supplementary Information Section~\ref*{ssec:VisualisationArtifact}).
    They should not be confused with topological features such as strings, but are instead thought of as another contour line.
    
    The phase displayed in the right column of Figure~\ref{fig:Reconstructions} is notably inhomogeneous.
    These phase maps represent the projection of the surface-local lattice displacement field onto the measured (112) scattering vector.
    Consequently, while these data resolve the $c$-axis displacement of the \ch{Dy} ions~-- which, as the heaviest species, dominate the X-ray scattering and undergo significant trimerisation-induced longitudinal shifts~\cite{%
        Najeeb_et_al_2025}%
    ~-- the current results constitute a measurement of a single component of the displacement.
    
    Across all four samples, a distinct lamellar morphology is observed; the crystals are characterised by a pronounced anisotropy, appearing thin along one dimension while remaining significantly elongated in the other two.
    This plate-like geometry is consistent across the four samples.
    Although total volumes and dimensions vary, the plate-like geometry is a consequence of the sample preparation for these specific particles.
    The crystals' volumes were measured to be \micron{0.167}$^3$ for crystal~A, and \micron{0.123}$^3$, \micron{0.221}$^3$, and \micron{0.121}$^3$ for crystals~B, C, and~D, respectively.
    
    While the sparse distribution of microparticles on the substrate makes correlative imaging of the specific reconstructed specimens via complementary microscopy techniques challenging, the BCDI amplitude maps independently provide high-fidelity 3D morphological reconstructions.
    These reconstructions provide the structural foundation for future internal strain analysis.
    
    Consistent with the established application of BCDI for resolving topological strings in hexagonal manganites~\cite{%
        Najeeb_et_al_2024,
        Najeeb_et_al_2025}%
    , we here apply this post-processing methodology to investigate the \ch{DyInO3} system.
    Internal analysis of the phase distribution within the heated \ch{DyInO3} particle reveals the presence of multiple distinct topological strings.
    \textbf{%
        ``Vortex'' is hereby the term used when referring to the phase winding visualised around the topological string}%
    , an exemplification of which is made within the Supplementary Material's Section~\ref*{ssec:VisualisationArtifact} along with an explanation of a visualisation artifact.
    The $2\pi$ winding of the reconstructed phase represents the system cycling through the six degenerate structural trimerisation states, identifying the singular space where these domains meet as topological strings.
    Therefore, \textbf{%
        in each 2D slice through the crystals, a vortex is an observed winding around a vortex core and, throughout this work, vortex cores are the visualisation features observed as junctions between the topological strings and the slicing planes}.
    
\begin{figure}[!h]
        \centering
        \includegraphics[%
            width=.98\textwidth]{%
            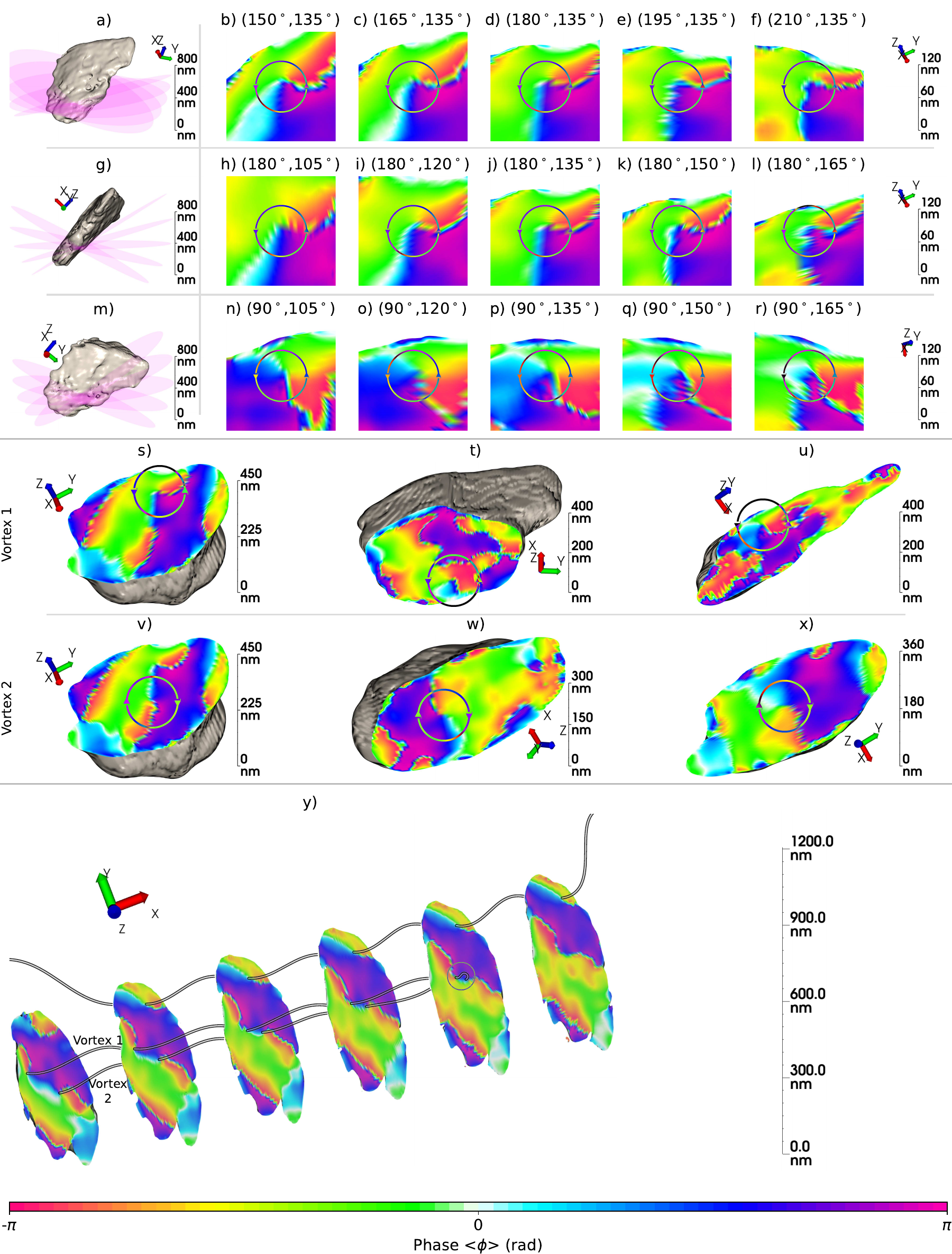}
        \vspace{-3pt}
        \caption[%
            Vortices within Crystal~A%
        ]{%
            \textbf{%
                Vortices within Crystal~A.}
            BCDI reconstruction of the plate-like Crystal~A showing two vortices' cores.
            \textbf{a-r)} Evolution of the phase pattern on different cross-sectional slices (normal annotated above with azimuthal $\eta$ and polar $\psi$, respectively) through the first found vortex.
            a), g), and m) illustrate the geometry of the sectioning planes displayed in b-f), h-l) and n-r), respectively.
            The \textbf{s-x)} section provides high-resolution views of the windings corresponding to the first found Vortex~1 and Vortex~2.
            The twisting patterns in the phase maps (ranging from -$\pi$ to $\pi$ rad) are marked with circles for clarity.
            \textbf{y)}
            Serial phase cross-sections, each slab 10~nm thick, arranged 600~nm apart to illustrate the volumetric continuity of topological strings (curved grey rods), one passing through several slabs before looping back (high-contrast circle).}
        \label{fig:CrystalAVortices}
    \end{figure}

    \textbf{Figure~\ref{fig:CrystalAVortices}} focusses on the vortices found in Crystal~A.
    Figures~\ref{fig:CrystalAVortices}a-r) illustrate the evolution of the internal phase ($\phi$) as these planes are rotated around the localised core of Vortex~1.
    Each subfigure is annotated with the direction of the sectioning plane's normal in $\eta$ and $\psi$ angular values, respectively.
    The left column (Figures~\ref{fig:CrystalAVortices}a, g, and m) shows the planes that slice the crystal within each row.
    
    Figures~\ref{fig:CrystalAVortices}s-x) show the enlarged cross-section phase information within two identified vortices, Vortex~1 and Vortex~2, respectively.
    Features following lines of the same colour (e.g., white at 0~rad) are isophases that represent identical atomic displacements within the lattices.
    Vortices are the points where the isophases intersect, being surrounded by all the colours displayed in the phase spectrum.
    Supplementary Video ``CrystalA\_Pinwheels.mp4'' shows a clipped phase through Crystal~A intersecting multiple vortices and where the artificial incrementation of the phase throughout the crystal emphasises the phase winding of those vortices.
    Each of the vortices is encircled in Figures~\ref{fig:CrystalAVortices}a through \ref{fig:CrystalAVortices}x to primarily show the location of the vortex within the clipped phase image and secondarily to emphasise the vortex-like feature if visible.
    Figures~\ref{fig:CrystalAVortices}s and~\ref{fig:CrystalAVortices}v share the same slice through the crystal and display both vortices~1 and~2 in each.
    The two vortices' cores are separated by approximately 130~nm in the cross-section plane and their windings are opposite to one another.
    All the observed phase windings in each slicing plane, including the ones from the other crystals, are generated by the topological strings.
    
    The network of strings is intricate, sometimes appearing and forming loops within the bulk of the crystal.
    To resolve the 3D trajectory and connectivity of the identified vortex cores, the reconstructed phase volume of Crystals~A is sectioned into a series of six 10-nm-thick slabs and spread apart by 600~nm.
    The internal phase distribution within each slab is mapped as shown in
    Figure~\ref{fig:CrystalAVortices}y.
    The propagation through these vortices' cores is highlighted by the introduction of topological strings: curved rods that pass through the centres of the vortices in each successive slice.
    This visualisation allows for a direct comparison of how the strings navigate the internal displacement environment of different crystal morphologies.
    These lengths are longer than the determined resolution of our measurements, which can be found within the Supplementary Information's Section~\ref*{ssec:PRTF}.
    
    Methodologically, tracing the topological strings is possible from following their generated vortices' cores, vortices being the strings' direct effects observed in the slicing planes at any positions within the crystal.
    Supplementary Figures~\ref*{sfig:CrossSectionsCrystalA1} and~\ref*{sfig:CrossSectionsCrystalA2} show eight additional vortices' cores at other positions.
    
    Supplementary Information's Section~\ref*{ssec:RemainingCrystals} presents some vortices found within Crystals~B, C, and~D in a similar fashion to Figure~\ref{fig:CrystalAVortices}.
    Additional vortices found within Crystals~B and~D are presented in Supplementary Information's Figures~\ref*{sfig:CrossSectionsCrystalB} and~\ref*{sfig:CrossSectionsCrystalD}.
    Supplementary Figure~\ref*{sfig:StringsThroughSlabs} illustrates strings propagating through slabs of both Crystals~A (same image as
    Figure~\ref{fig:CrystalAVortices}y)
    and~D for comparison.
    
\begin{figure}[!h]
        \centering
        \includegraphics[%
            width=\textwidth]{%
            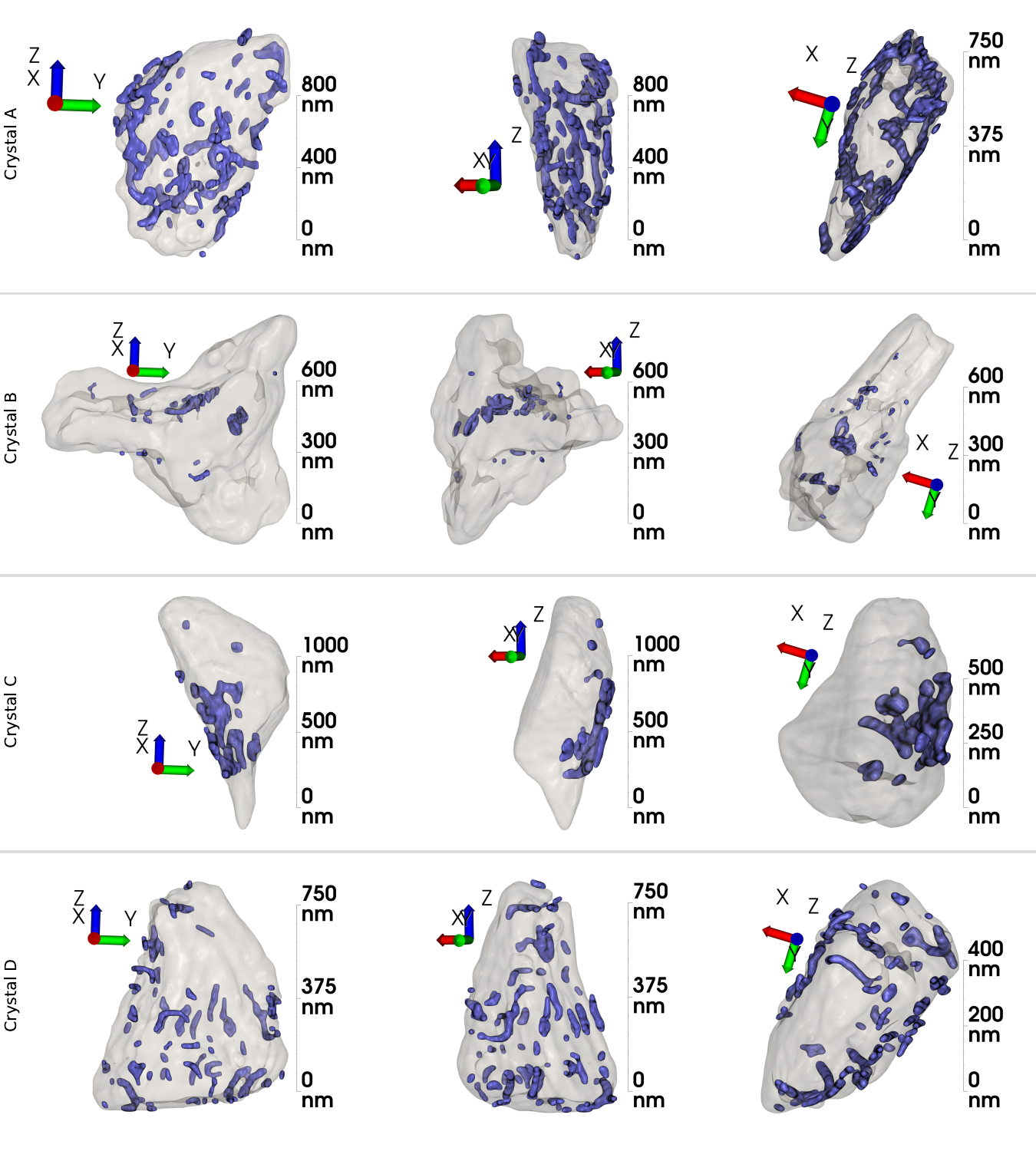}
        \caption[%
            Volumetric mapping of 3D topological string networks in \ch{DyInO3} particles%
        ]{%
            \textbf{%
                Volumetric mapping of 3D topological string networks in \ch{DyInO3} particles.}
            The translucent surfaces represent the reconstructed morphology of the four studied crystals (A--D).
            The internal opaque structures illustrate the continuous topological strings, manually traced through the 3D phase volume by identifying the coordinates of the vortices in sequential cross-sections.
            Each row displays the crystal from three distinct perspectives (similar to the ones from Figure~\ref{fig:Reconstructions}) to reveal the spatial trajectories, connectivity, and local density of the string networks.}
        \label{fig:StringsThroughCrystals}
    \end{figure}

    Topological strings identified via vortex cores are mapped as detailed in the `Methods' section and shown in \textbf{Figure~\ref{fig:StringsThroughCrystals}}.
    The vortices' cores' locations are determined with a precision of up to 1.47$\pm$0.60~nm.
    It is important to emphasise that this positional uncertainty reflects the localisation precision of an isolated topological feature rather than the two-point spatial resolution of the reconstruction (PRTF values between $16.9$--$30.8$~nm).
    
    Figure~\ref{fig:StringsThroughCrystals} displays three orientations for each crystal to account for the non-linear trajectories of the strings.
    The opaque rods represent the paths of the strings.
    This mapping reveals that the strings are not merely straight line segments, but exhibit significant curvature and even looping as they navigate the atomic displacements and interact with the crystal boundaries.
    For example, some short topological strings are found within all crystals that touch their respective surfaces at very proximal points.
    Most notably, the scarcely populated Crystal~B displays such strings, as well as some of the shortest loops within.
    This global perspective allows for a quantitative comparison of the defect topology across different morphologies.
    
    To provide a quantitative basis for the observed 3D string networks, we report the Path Distribution Functions (PthDF)~\cite{Najeeb_et_al_2025} and the Alignity (hereby defined as the reciprocal tortuosity, $1/\tau$=$L/C$, where $L$ is the Euclidian distance between a string's ends and $C$ the string's total length) for all identified topological strings.
    The latter's introduction is considered necessary instead of its reciprocal, the tortuosity, primarily because of its codomain.
    Mapping the topological string geometry within a (0,1] interval provides significantly improved statistical legibility compared to the unbounded [1,+$\infty$) range associated with standard tortuosity metrics.
    This normalisation facilitates a more intuitive and direct quantitative comparison of defect complexity across the varied crystal morphologies.
    
\begin{figure}
        \centering
        \includegraphics[%
            width=\textwidth]{%
            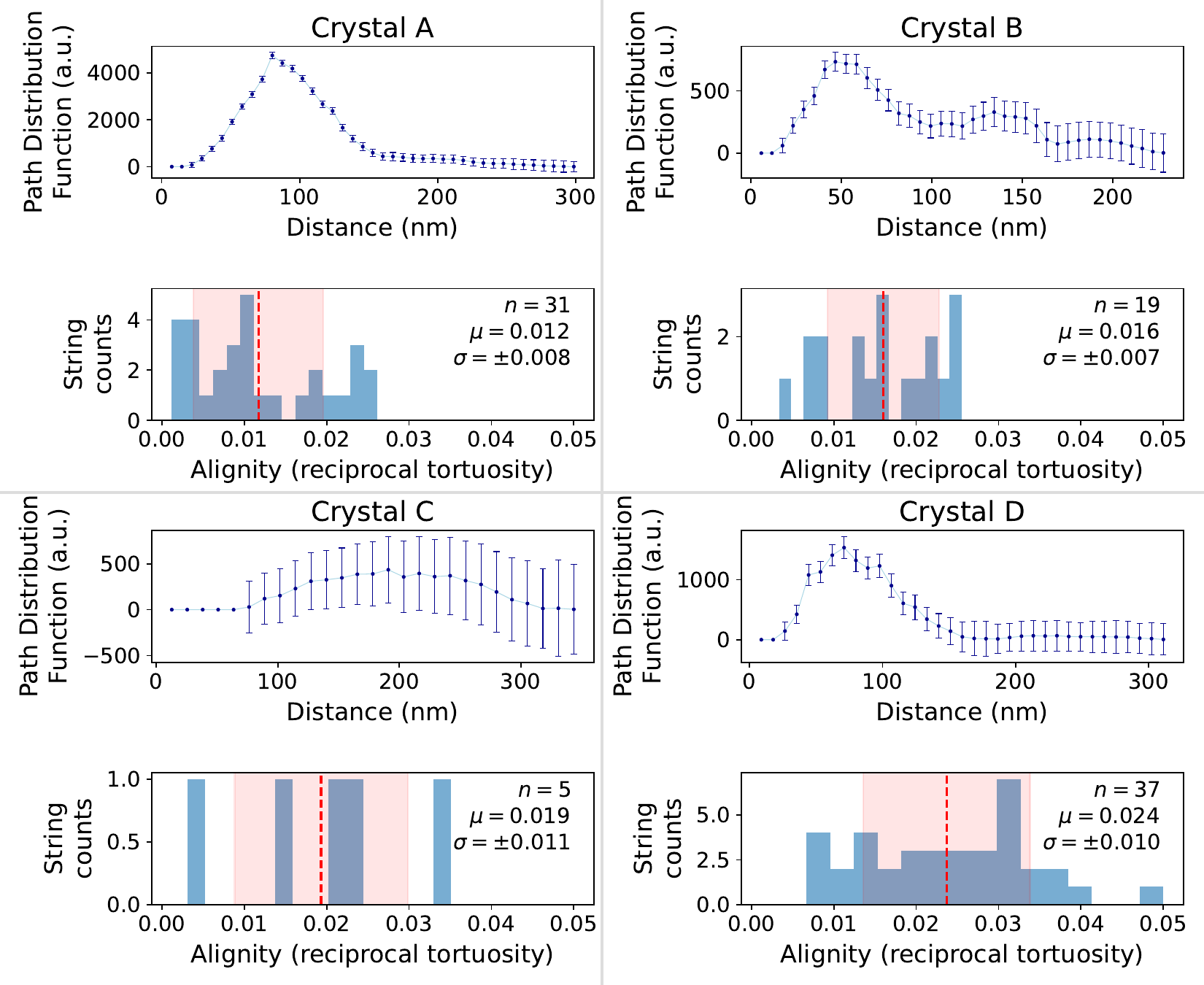}
        \caption[
            Statistical analysis of topological string networks in \ch{DyInO3}%
        ]{%
            \textbf{%
                Statistical analysis of topological string networks in \ch{DyInO3}.}
            Each quadrant is dedicated to the statistics of the strings identified within each crystal.
            Each quadrant's top graph displays the Path Distribution Function (PthDF), representing the probability density of inter-string distances.
            The peaks indicate characteristic spatial correlations (mean separations) within the string networks.
            Bottom histograms of each quadrant display the distribution of the alignity (reciprocal tortuosity, $1/\tau$=$L/C$, where $L$ is the Euclidian distance between a string's ends and $C$ the string's total length) for all identified strings within each crystal volume.
            The total string count for each sample is noted on the y-axis.
            All crystals exhibit alignity values below 0.05, identifying the defects as highly coiled or closed-loop structures.
            Crystal~D shows a shift toward higher alignity, consistent with more elongated string propagation, while Crystal~A exhibits the highest density of tight, looping tangles.}
        \label{fig:PathStatistics}
    \end{figure}

    \textbf{Figure~\ref{fig:PathStatistics}} shows the results of a statistical analysis run on the crystals' strings.
    Each quadrant of Figure~\ref{fig:PathStatistics} is dedicated to one crystal, the top half of each quadrant displaying the Path Distribution Function of the strings and the lower half showing the calculated alignity distribution of the strings.
    The string counts (totalling 31 and 37 for Crystals~A and~D, respectively, compared to only 5 for the significantly larger Crystal~C) provide a numerical confirmation of the crystals' variability from one another.
    The comparatively large uncertainties in the PthDF of Crystal~C reflect the limited statistics associated with its small string population (n=5), which increases the sensitivity of the distribution to variations between individual string trajectories.
    Based on the string counts and the calculated volumes, the string densities are 185.6, 154.5, 22.6, and 305.8~strings/\textmu m$^3$ for crystals~A, B, C, and~D, respectively.
    However, the strings' trajectories could reach the exterior of the crystal and possibly meet outside of the measured volumes.
    These results suggest that the observed population of topological strings is not solely a volume-dependent process.
    
    The alignity distributions offer further insight into the 3D geometry of these defects.
    All identified strings possess an alignity value below 0.05, meaning the Euclidean distance between a string's endpoints is less than 5\% of its total integrated path length.
    Therefore, these values suggest all strings are largely closed-loop or highly coiled configurations.
    While Crystal~A shows a tight clustering of strings with extremely low alignity ($\approx$0.01), Crystal~D exhibits a broader distribution extending toward 0.05.
    This quantifies the visual evidence of parallel propagation in Crystal~D versus the localised, tangled nature of the defects in Crystal~A.
    The Supplementary Material's Section~\ref*{ssec:vsNajeeb} shows the same PthDF and Alignity calculations applied to the data from \citet{%
        Najeeb_et_al_2025}%
    , the former already published, but displayed here for completion and comparison purposes only.
    The reconstruction from \citet{%
        Najeeb_et_al_2025}
    shows topological strings of a more consistent behaviour (less tangled) compared to this work's results, a feature also confirmed by the Alignity histogram from Supplementary Figure~\ref*{sfig:NajeebsAlignity}.
    
\begin{figure}[!h]
        \centering
        \includegraphics[%
            width=\textwidth]{%
            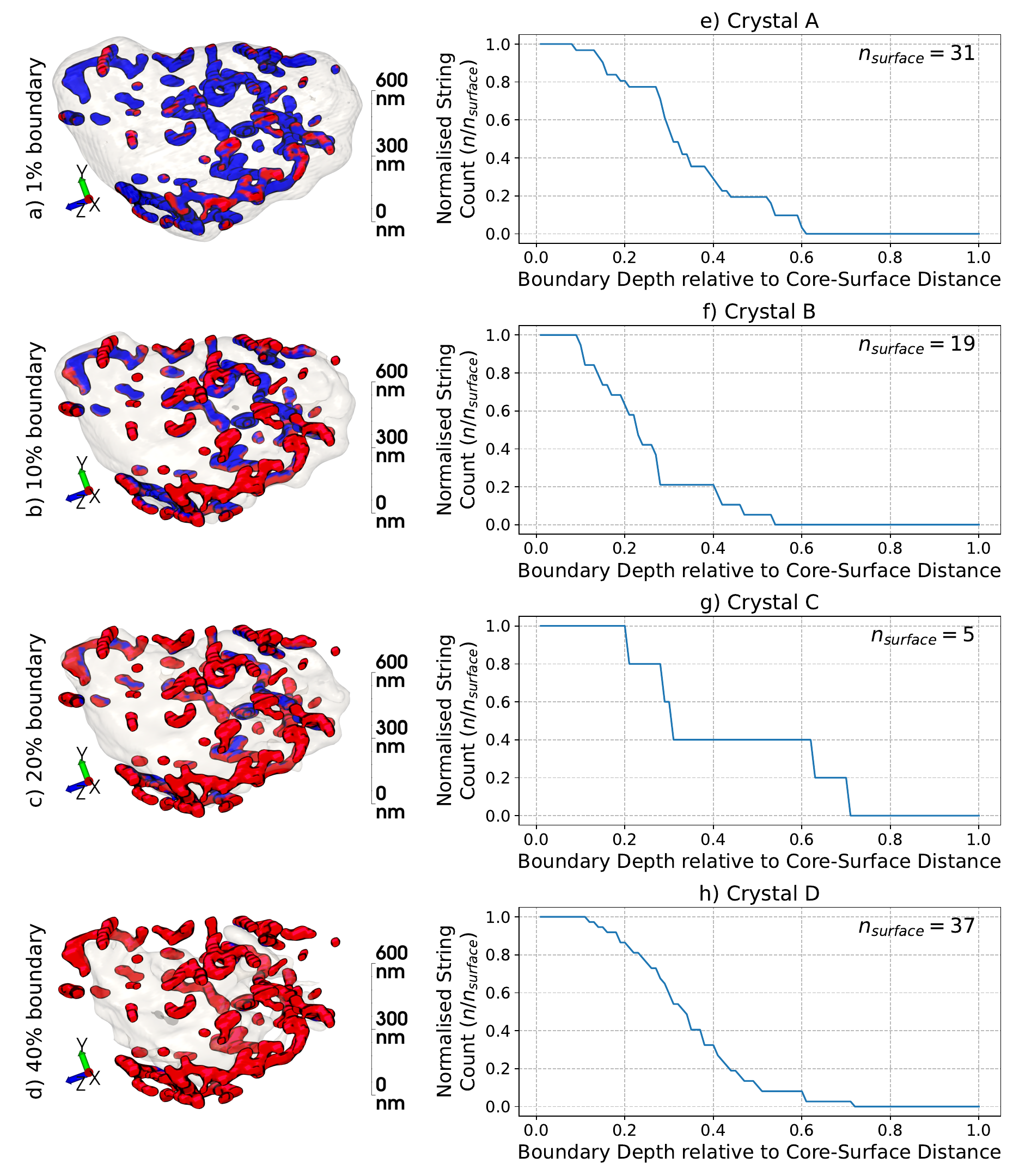}
        \caption[%
            Geometric persistence of topological string networks%
        ]{%
            \textbf{%
                Geometric persistence of topological string networks.}
            \textbf{(a–d)} 3D visualisations of the defect network in Crystal~A as the sampling volume is restricted to increasingly deeper core regions.
            The boundary depth is defined as the normalised distance from the crystal surface toward the geometric core.
            The boundary object (grey) is varied to determine the external (red) and internal (blue) portions of the strings.
            As the boundary object shrinks, a string is removed from the count once it becomes fully external to the boundary object.
            Also, the strings were smoothed (compared to Figure~\ref{fig:StringsThroughCrystals}) to ensure minimal leaking into neighbouring depth boundaries.
            \textbf{(e–h)} Number of uniquely identified topological strings remaining as the sampling volume is shrunken from the surface (0.0) to the core (1.0). Sensitivity analysis performed by varying the string-identification threshold by $\pm$4\% yielded identical results across all depth increments.}
        \label{fig:StringsInCores}
    \end{figure}

    To quantify the volumetric penetration of the topological defects, we present a geometric analysis that measures the persistence of strings as a function of their physical distance from the crystal surface.
    The procedure involves iteratively shrinking the investigated volume from the exterior boundary toward the geometric core.
    This process is illustrated in \textbf{Figures~\ref{fig:StringsInCores}a--d}, where the total volume analysed within Crystal~A is restricted by increasing boundary depth thresholds.
    At a 1\% threshold (Figure~\ref{fig:StringsInCores}a), nearly the entire crystal bulk is considered, while at 40\% (Figure~\ref{fig:StringsInCores}d), the analysis is limited to the innermost 60\%.
    By identifying unique topological segments within these shrinking cores, we can determine the maximum depth each string reaches relative to the normalised core-surface distance.
    
    The resulting persistence curves, shown in \textbf{Figures~\ref{fig:StringsInCores}e–h}, demonstrate a remarkably consistent decay profile across all four specimens.
    Regardless of the total string density or crystal morphology, the number of uniquely determined strings remains stable in the near-surface region before undergoing a steady, progressive decay.
    In all cases, a significant portion of the topological network persists beyond a boundary depth of 0.2, with the population finally vanishing as the sampling volume approaches the absolute geometric centre.
    This shared behaviour indicates that the strings are robust volumetric features that navigate a substantial portion of the crystal bulk.
    The confidence intervals calculated at $\pm$4\% of the string identification threshold are below the resolutions of our measurement.
    Additional individual string propagation and localisation as a function of depth analysis is provided in the Supplementary Information Section~\ref*{ssec:StringsLocalisationAnalysis}.
    
    \FloatBarrier
    
\section{Discussion}\label{sec:Discussion}
    In the case of Crystal~D slices (Figure~\ref*{sfig:StringsThroughSlabs} bottom), the topological strings propagate through the volume in a largely parallel fashion.
    Interestingly, an analysis of the phase winding around these parallel strings reveals that seemingly unconnected vortices possess the same sense of rotation (topological charge).
    Because these vortices remain isolated and do not connect within the observed volume, they maintain a consistent winding direction.
    This is consistent with previous studies on similar hexagonal manganite material systems~\cite{%
        Najeeb_et_al_2025}.
    
    Crystal~A, however, exhibits a much more intricate topological interaction.
    While the physical origin of this distinct configuration cannot be established from the present measurements, resolving it volumetrically reveals that the apparently different vortex behaviour arises from the three-dimensional connectivity of the topological strings.
    One of the primary strings is observed to loop back through the sequence of slabs (see circled Figure~\ref{fig:CrystalAVortices}g), re-intersecting the clipping planes at a different spatial location.
    This looping behaviour is directly linked to the opposite winding directions observed in the cross-sectional analysis.
    Specifically, the segment of the string that returns through the slabs corresponds to the vortices that necessarily wind in the opposite direction to the initial core.
    Both Crystals~A and~D exhibit long-range string propagation, despite the different behaviour.
    Furthermore, the irregular Crystal~B shows a unique locally high density of shorter and looping strings.
    
    To contextualise these volumetric results with established literature for isostructural hexagonal systems, we consider the vortex densities reported for bulk \textit{R}\ch{MnO3} ceramics~\cite{%
        Meier_et_al_2017}.
    While surface-sensitive probes typically report a two-dimensional density (\textit{n=}10$^{-3}$ to 10$^1$ \textmu m$^{-2}$~\cite{%
        Meier_et_al_2017,
        Chae_et_al_2012,
        Lin_et_al_2014}%
    ), our BCDI approach provides a direct measure of the 3D string density.
    The calculated string densities for the four reconstructed crystals vary from only 22.6~strings/\textmu m$^3$ of Crystal~C (fewest in the largest) to 305.8~strings/\textmu m$^3$ (most in the smallest) of Crystal~D, the others being 185.6~strings/\textmu m$^3$ and 154.5~strings/\textmu m$^3$ of Crystals~A and~B, respectively.
    
    Interestingly, the distribution of these strings is not spatially uniform; instead, they exhibit a clear tendency to cluster in specific regions of the crystal.
    These high-density clusters are particularly evident in the saddle-point regions of Crystal~B and the central bulk of Crystal~A.
    The most significant finding from the geometric depth analysis is the remarkable consistency observed across the specimen set.
    
    Similar spatial inhomogeneities in ferroelectric domain networks have previously been observed within grains of polycrystals of \ch{ErMnO3} and \ch{DyMnO3}~\cite{%
        Schultheiß_et_al_2022,
        Wolk_et_al_2024}.
    Such heterogeneity may arise from interactions between topological vortex cores and local elastic strain fields, which can strongly influence the spatial orgainisation of topological defects and related domain networks~\cite{%
        Wang_et_al_2014,
        Xue_et_al_2018}.
    
    Despite the variations in total defect density and the different heat treatments applied, the topological strings in all four crystals exhibit a nearly identical volumetric penetration pattern.
    The disappearance of all identified strings at boundary depths between 0.6 and 0.8 indicates a string-free region near the geometric centre of the reconstructed microparticles.
    This observation may be related to differences in the local mechanical properties of topological vortex cores and their associated domain-wall networks compared to the surrounding bulk.
    Previous studies have demonstrated that ferroelectric domain walls can exhibit distinct mechanical properties, including enhanced local mechanical compliance~\cite{%
        Stefani_et_al_2020,
        Nguyen_et_al_2023,
        Tan_et_al_2026}.
    Such differences could favour fragmentation along these defects during mechanical grinding, potentially contributing to the observed spatial distribution of strings.
    
\section{Conclusion}\label{sec:Conclusion}
    In summary, we have successfully imaged the one-dimensional topological strings across a series of \ch{DyInO3} microparticles using BCDI.
    The phase map information reveals phase vortex structures that define the path of multiple strings.
    The vortices appear with a preferential winding direction when unconnected through a topological string.
    Any strings that turn or loop back, however, must necessarily manifest as counter-winding pairs to satisfy topological conservation.
    Quantitative analysis using path distribution functions and alignity metrics reveals that the topological strings found within the microparticles are largely distributed in the outher shells of the microparticles, suggesting that the topological strings' networks co-determine the structural stability and fragmentation of larger crystals during the grinding process.
    More broadly, the advanced imaging capabilities demonstrated here establish BCDI as a powerful approach for resolving the three-dimensional morphology and spatially varying structural response of individual \ch{DyInO3} crystals, providing a foundation for future multi-reflection measurements capable of reconstructing their strain fields and their evolution under external stimuli.
    
\section{Methods}\label{sec:Methods}
    \subsection*{Sample preparation}
        Synthesis was performed by solid-state reaction.
        The starting materials were \ch{Dy2O3} (99.9\% purity, Sigma-Aldrich, St. Louis, MO, USA) and \ch{In2O3} (99.5\% purity, Merck, Darmstadt, Germany).
        Both oxides were weighed in stoichiometric proportions and ball-milled (BML 5, Witeg Labortechnik GmbH, Wertheim, Germany) for 20~hours at 205~rpm using yttria-stabilised zirconia milling balls (5~mm diameter) and ethanol as the dispersion medium to ensure homogeneous mixing.
        After drying, the powder was calcined at \degs{1200}C and \degs{1450}C for 12~hours in ambient air with heating and cooling rates of 200~K/h (Entech Energiteknik AB, Ängelholm, Sweden).
        After the final heating step, the material was ground in a mortar.
        
        Before microstructural characterisation, lapping of the polycrystal was carried out utilising a 9-\textmu m-grained \ch{Al2O3} water suspension (Logitech, Glasgow, Scotland) followed by a subsequent polishing step utilising a silica slurry (SF 1 Polishing Fluid, Logitech).
        SEM is performed on a Helios NanoLab DualBeam Focused Ion Beam (Thermo Fisher Scientific, MA, USA) using secondary electrons for imaging.
        
        The preparation of both specimens that were investigated during the experiment involved the mixing of 50~mg of powdered \ch{DyInO3} in 5~ml of isopropanol (IPA), solution which was ultrasonicated for 20~minutes, and left to settle for one hour.
        Both substrates were Si wafers that were thoroughly cleaned.
        After the solution settled, the top of each clear solution was drop-casted onto an individual Si substrate.
        
        The first specimen (S1) had a Si substrate that was cut in the (111) plane, while the second specimen's (S2) substrate was cut in the (100) plane, both prior to the material deposition onto the surface.
        Of the two, only S1 was heated up to a temperature of \degs{650}C and rapidly quenched in less than a second to room temperature.
        S2 went through no thermal treatment.
        Therefore, note that, based on the studies of \citet{%
            Abrahams_2001}
        and \citet{%
            Tohei_et_al_2009}%
        , no sample was heated above the ferroelectric transition temperature.

    \subsection*{BCDI Experiment}
        The experiment was run at Diamond Light Source's Beamline I16: Materials and Magnetism.
        Bragg CDI required hard monochromatic X-rays with an energy of 9~keV.
        The whole experiment was performed in the vertical reflective geometry.
        
        We have simulated the allowed X-ray reflections using the crystallographic information files obtained from the Materials Project database (version v2025.04.10)~\cite{%
            MaterialsProject}
        for \ch{DyInO3} (mp-768149) and for Si (mp-149) within specialised X-ray diffraction simulation software~\cite{%
            Porter_Prestipino_2023}.
        In parallel, we have also run an in-house X-ray Diffraction measurement with a Cu K-alpha source (8.048~keV) to determine the real distribution of the crystals on the surface.
        This has facilitated our decision on the optimal reflection to investigate: (112) at $2\theta$=\degs{28.489}.
        Figure~\ref*{sfig:XRDSimulation} from the supplementary material shows the allowed reflections of \ch{DyInO3} and Si.
        Figure~\ref*{sfig:XRDCuKalpha} from the supplementary materials shows the in-house X-ray Diffraction measurement with determined reflections attributed to respective peaks.
        
        Each sample's experiment began with a series of raster search scans to look for crystals that were adequate for BCDI.
        Once a set of promising microparticles' diffraction patterns were found, we have determined their precise locations (translational and angular).
        This allowed us to obtain a set of finely-tuned coordinates where we would find the crystals throughout repeated BCDI rocking curve scans.
        In total, we have found a set of 10 promising crystals' diffractions, whose exact coordinates were catalogued to return for the automated BCDI rocking curve scan collection.
        Of these, only four were from the heated specimen.
        
        BCDI rocking curve scans consisted of repeating the same rocking curve scan 10 times for each crystal.
        Each individual Bragg CDI rocking curve scan was rocking the sample in increments of \degs{0.005}, acquiring a total of 201 frames with the diffraction patterns' centroids in the middle frame, and exposing the crystal for 5~s for each frame.%
        Each frame was captured with a QuadMerlin detector situated at 1.31~m away from the sample.
        
    \subsection*{Phase Retrieval}
        Of the 10 captured diffraction patterns, only four proved to be reconstructible, of which only one was from the heated substrate.
        A Phase Retrieval protocol was used throughout all four crystals to reach the results and it can be split into multiple sections.
        Firstly, since each crystal's diffraction pattern was scanned 10 times, an alignment and summation algorithm compiled each singular diffraction pattern for a crystal using a centroid-based calculation to ensure data consistency and improved signal-to-noise ratios.
        
        Following this data enhancement, further work employed the use of Bonsu, the Interactive Phase Retrieval Suite, including the reproduction of all the figures displayed in this work~\cite{%
            Newton_et_al_2012}.
        Each phase retrieval attempt started with a series using shrinking, prismatic real-space constraints to reach a stable morphology.
        Once such a morphology was achieved, a series of shrink-wrap algorithms with a reducing kernel was employed to minimise the support volume while ensuring the reconstructed density remained well-contained within the boundaries of the real-space constraint.
        After establishing a sufficiently tight support, a standard phase retrieval cycle was performed.
        For each crystal, the same algorithm was run from 10 independent random-phase starts.
        To mitigate the effects of stagnant states and localised minima, these 10 individual outputs were consolidated into a single representative reconstruction via complex averaging (calculating the circular mean of the phase weighted by the density).
        
        This resulting average served as the high-fidelity seed for the final refinement phase and provided the basis for the construction of the final real-space support.
        This ultimate refinement consisted, as until this point generally for any reconstruction run, of 150 iterations of the Hybrid Input-Output (HIO) algorithm, immediately followed by 100 iterations of the Error Reduction (ER) algorithm to ensure convergence toward the most physically consistent solution.
        
        The quality and resolution of the final reconstructions were assessed using the Phase Retrieval Transfer Function (PRTF), which measures the consistency of the phase across independent starts.
        Detailed PRTF curves and spatial resolution estimates for each crystal are provided in the Supplementary Information Figure~\ref*{sfig:PRTF}.
        The determined spatial resolutions are 30.8~nm, 16.9~nm, 26.1~nm, and 22.7~nm for Crystals A through D, respectively.
        Furthermore, the fidelity of the results was verified by visual comparisons of the Fourier transforms of the final reconstructions against the initial experimental diffraction data, confirming that the key structural features and speckle patterns were accurately recovered (see Supplementary Figure~\ref*{sfig:FTvsDiff}).
        
        Quantitatively, the accuracy of the reconstruction was evaluated using a residual error calculation, defined as the chi-squared value ($\chi^2$) between the experimental intensity and the calculated intensity from the Fourier-transformed reconstruction (as defined in Equation~\ref{eq:ChiSquaredDef}).
        The ultimate fidelity values for all crystals are summarised in Table~\ref*{tab:ChiSquaredValues}, representing the normalised agreement between the phase retrieval results and the raw experimental observations.
        
        \begin{equation}
            \chi^2= \frac{ \sum_i \left( \sqrt{ \|D^i \|}- \sqrt{ \|R^i \|} \right)^2}{ \sum_i \|R^i \|}
            \label{eq:ChiSquaredDef}
        \end{equation}
        
        where $D^i$ is the experimentally obtained diffraction pattern's term $i$ of the crystal, and $R^i$ is the $i^\textrm{th}$ term of the Fourier Transform of the phase retrieval reconstruction array of the crystal.
        
        Considering the experimental setup, the phase retrieved throughout this study spans from -$\pi$ to $\pi$ which directly corresponds to a maximum displacement along the momentum transfer vector $\bar{Q}$.
        The magnitude of the scattering vector was calculated as 22.45~nm$^{-1}$.
        Therefore, the maximum atomic displacement shown by the phase along the scattering vector is $\pm$1.3996\AA.
        
    \subsection*{Vortices' Localisation and Strings' Identification}
        Following the successful reconstruction of the crystals and the discovery of vortices within the lattices, the individual strings required tracing.
        At the time of this report's writing, a reliable, automated method to determine strings' paths and vortices' locations is still a work in progress.
        The current work presents findings after a manual procedure, explained herein.
        
        Slicing the crystals at any coordinate with a plane using Bonsu~\cite{%
            Newton_et_al_2012}
        displays the phase within that clip.
        Vortices are the regions where the entire phase from the unit circle rotates around a point, which we call the vortex core.
        Since these are singularities where the full phase circle collapses, these cores tend to appear as lacking density.
        
        Due to the uncertainty of the vortices' cores' location, the manual approach involved picking upwards of 10 points around each vortex observed in each slice, points that were as circumscribable as possible.
        The coordinate of the vortex core was determined just by averaging these picked points around it.
        Considering the typical displacement and the number of the picked points around each vortex core, each core's location was determined with an error of up to 1.47$\pm$0.60~nm.%
        This averaging across the core's neighborhood significantly reduces the positional uncertainty of the centroid below the formal image resolution, analogous to centroid-fitting in super-resolution localisation techniques.
        The tracking of vortex cores relies on feature localisation rather than two-point resolution, thus errors in localising smaller than the calculated PRTF resolution are allowed.
        
        After picking the sets of points around each vortex from a slice, the manual string tracing would continue with a neighbouring slice along the clipping normal displaced by 5.8~nm to 14.5~nm, depending on the normal's direction and the crystal.
        These spacings are determined by the real-space coordinates of the voxels from the reconstructions; therefore, counts based on uninterpolated data.
        After sweeping through the crystal in one direction and cataloguing each vortex' coordinates as such, to obtain a complete set of all possible vortices, the sweep would be done in the other two orthogonal directions similarly.
        This omni-directional, multi-point picking and averaging, tracing technique was applied to all the crystals.
        
        In total, this manual tracing procedure has identified at least 387, 113, 76, and 276 vortex cores for Crystals~A, B, C, and D, respectively.
        The uncertainty in this number of vortices arises from different number of vortex cores being observed while sweeping along different directions.
        The strings' identification following the discreet vortex localisation was automated and adapted from the same script used by \citet{%
            Najeeb_et_al_2025}%
        ; however, the discreet vortices appearing only for short distances (below their respective crystals' resolutions) were eliminated prior to this calculation.
        Since this was the only step of this tracing that was automated, we intend to correct this by developing a fully automated procedure of determining vortex cores in the near future.
    
    \backmatter
    
    \bmhead{Supplementary information}
    \begin{description}[style=unboxed, font=\ttfamily, leftmargin=!, labelwidth=5cm, itemsep=5pt]
        \item[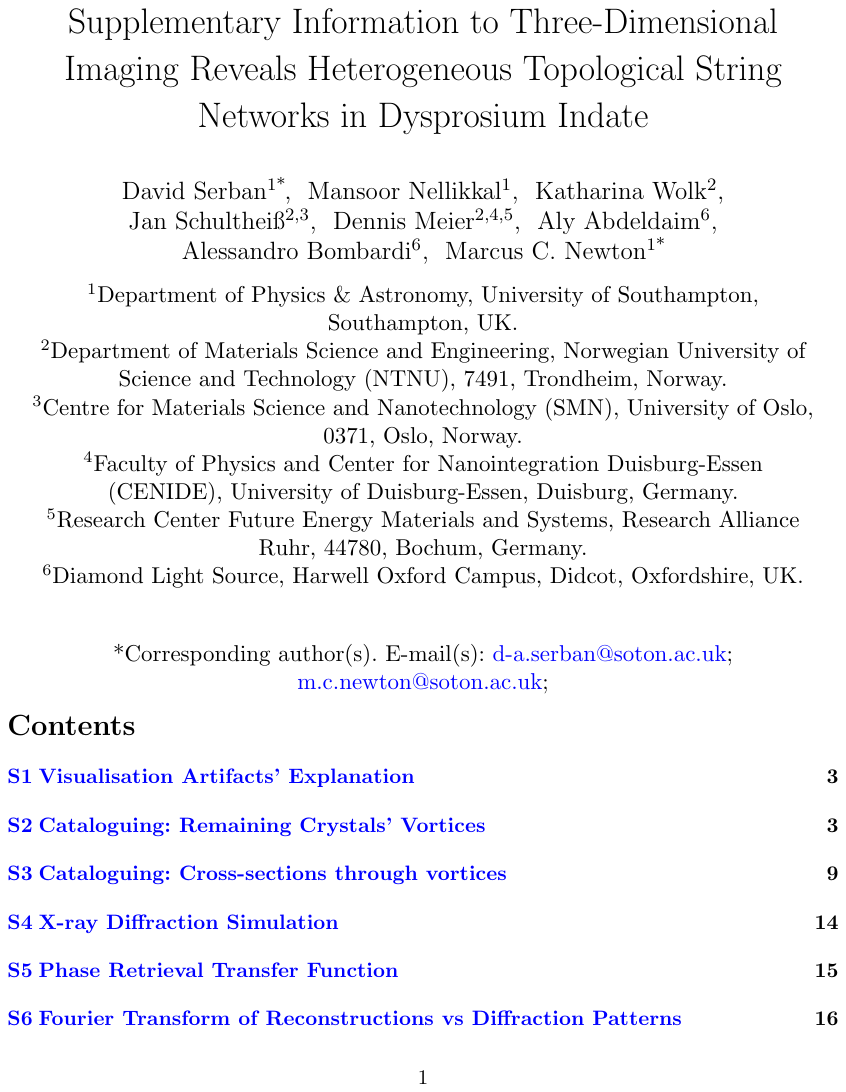] Document containing the additional information referenced in this paper.
        \item[CrystalA\_Pinwheels.mp4] shows a clipped phase through Crystal~A intersecting multiple vortices and where the artificial incrementation of the phase throughout the crystal emphasises the phase swirl around those vortices.
    \end{description}
    
    \bmhead{Acknowledgements}
    This work was supported by United Kingdom Research and Innovation (UKRI) grants UKRI1070 and MR/T019638/1 for the University of Southampton Department of Physics \& Astronomy and Diamond Light Source.
    The authors thank Diamond Light Source for the allocated time on \BeamlineID under the \BeamtimeID proposal.%
    J.S. and D.M. acknowledge funding from the European Research Council (ERC) under the European Union's Horizon 2020 Research and Innovation Program (Grant Agreement No. 863691).
    J.S. acknowledges support from the Research Council of Norway through the Researcher Project for Scientific Renewal programme under Project No. 357912.

\bibliography{references}

\end{document}